\documentclass[aps,pra,twocolumn,superscriptaddress,showpacs,showkeys,amsmath,amssymb]{revtex4}
\usepackage{amsfonts}
\usepackage{amssymb,amsmath}
\usepackage{mathrsfs}
\usepackage{latexsym}
\usepackage{amsmath}
\usepackage[cp1251]{inputenc}
\usepackage{graphicx}
\usepackage{dcolumn}
\usepackage{bm}
\usepackage{color}

\RequirePackage{ifthen}
\RequirePackage[pdfstartview=FitH]{hyperref}
\begin{document}
	
	\title{Quench dynamics of low-dimensional fermions with three-body interaction}
	\author{V.~Polkanov\footnote{e-mail: cogersum92@gmail.com}}
	\affiliation{Professor Ivan Vakarchuk Department for Theoretical Physics, Ivan Franko National University of Lviv, 12 Drahomanov Street, Lviv, Ukraine}
	\author{V.~Pastukhov\footnote{e-mail: volodyapastukhov@gmail.com}}
	\affiliation{Professor Ivan Vakarchuk Department for Theoretical Physics, Ivan Franko National University of Lviv, 12 Drahomanov Street, Lviv, Ukraine}

	\date{\today}

	
	
	\begin{abstract}
    The quench dynamics of the closed-channel trimer formation is studied by means of the recently proposed [V.~Polkanov and V.~Pastukhov, Phys.~Rev.~A {\bf 109}, 043322 (2024).] narrow-Feshbach-resonance type model for the three-body interaction. Starting from the bound state of three $SU(3)$ fermions interacting through the contact zero-range three-body potential and then switching on the interaction to an arbitrary finite range, we calculated the probability of closed-channel molecule formation. A somewhat inverse evolution of the system initially prepared in a state with the closed-channel trimer is explored.
	\end{abstract}
	
	\maketitle
\section{Introduction}
Insight into the dynamics of a quantum system prepared not in an eigenstate of its Hamiltonian is key to understanding many processes in nature, including steady-state formation, thermalization of many-body systems, quantum transport, decoherence, relaxation dynamics after a quantum quench, and information scrambling in interacting systems. In the case of ultracold atomic gases, many of these complex phenomena at the fundamental level arise from peculiarities of few-body evolution. Almost perfect isolation from the environment and the interparticle interaction strength that can be tuned via magnetic Feshbach resonances \cite{Chin_10} make ultracold atomic systems an ideal playground for studying these complex phenomena (see Ref.~\cite{Polkovnikov_11} for a review). The quench dynamics of two-component fermionic systems with pairwise contact potential is well-documented in few- \cite{Kerin_20,Nandy_22} and many-body \cite{Andreev_04,Gurarie_09,Yuzbashyan_15} limits, with experimental observation \cite{Dyke_21} of the nonequilibrium superfluid formation at unitarity. Quenches in a Bose gas to the resonant regime, in which the dynamics is governed by few-body correlations, have been studied both theoretically \cite{Yin_13,Corson_16} and experimentally \cite{Makotyn_14}. For narrow resonances, the closed-channel molecular state plays a significant role, with the evolution after a quench depending strongly on the resonance width \cite{Ahmed-Braun_22}. 

In the last decade, systems with a leading-order three-body interaction attracted much attention in the literature (for reviews of three-body forces, see Refs.~\cite{Hammer_13,Endo_25}; for few-body Bose gases in low dimensions, see Ref.~\cite{Mistakidis_23}). This should not be confused with the three-body effects \cite{Wang_Tan_22,Wang_Tan_23,Werner_24,Leyronas_26} in systems with two-body interaction; those quench dynamics were also discussed \cite{Kerin_22a,Kerin_22b}. Effective three-body forces naturally arise for atoms and molecules, e.g., from virtual excitations of higher states or through the dissipative three-body loss \cite{Buchler_07,Daley_09}, or as a result of the transverse confinement \cite{Mazets_08}. Other scenarios for the generation of effective three-body forces in cold-atom setups include the two-component and Rabi-coupled Bose gases \cite{Hammond_22,Tiengo_25}; schemes for creating pure three-body potentials in free space and on an optical lattice \cite{Petrov_14a,Petrov_14b}. The residual three-body interaction governs the few-body physics and collective phenomena near a two-body zero crossing \cite{Valiente_19,Pricoupenko_Petrov_19}. In the context of Bose--Fermi dualities \cite{Sekino_Nishida_21,Valiente_20,Valiente_21}, inclusion of the three-body contact interaction is mandatory for a correct renormalization. In one dimension, the three-body problem is kinematically equivalent to the two-dimensional two-body one and, as a consequence, exhibits a quantum scale anomaly \cite{Drut_18}. The logarithmic dependence of the three-body coupling constant on the ultraviolet cutoff predetermines the few- \cite{Nishida_18,Guijarro_et_al,Pricoupenko_18,McKenney_19} and many-body \cite{Sekino_Nishida_18,Pastukhov_19,Valiente_Pastukhov_19,Maki_19,McKenney_20,Czejdo_20,Akagami_21,Morera_22,Tajima_22,Guo_23,Tajima_24,Perez_Cruz_25,Tajima_25,Polkanov_26b} properties of bosons and three-component fermions. In Fermi-bipolaronic setups with only one component macroscopically occupied, the medium-induced few-body bound states \cite{Hryhorchak_26a,Hryhorchak_26b} emerge. Beyond one dimension, the contact three-body interaction is not renormalizable, making the few-body phenomena even richer. Exactly in two dimensions, four bosons at a three-body resonance exhibit the semisuper Efimov effect \cite{Nishida_17}, which in fractional dimensions gives way to standard Efimov physics \cite{Hryhorchak_22,Polkanov_26a} (see also Ref.~\cite{Nishida_Tan_11} for the Efimov physics in reduced dimensions). In fractional dimensions, however, the contact three-body potential is no longer renormalizable, which requires, already in the four-body sector, introducing an additional length scale \cite{Hryhorchak_22}. This motivates the use of a finite-range regularization. Recently, we proposed \cite{Polkanov_24} a local model of a narrow Feshbach resonance in the three-body channel, in which three fermions of different `colors' are coupled to a closed-channel trimer with the effective range $r_0$ controlling the coupling. For equal masses, the Efimov effect is absent, and in the limit $r_0\to 0$ the model reduces to $SU(3)$ fermions with a contact three-body interaction. The static properties of this model (in particular, universal $p$-wave tetramers) were studied, while the time-dependent behavior of the trimer, i.e., how the finite range of the interaction affects the evolution of the system, has not been addressed.

In the present paper, we fill this gap by studying the quench dynamics of a trimer in the narrow-resonance model for the three-body interaction in $d$ spatial dimensions. We consider two protocols: (i) the system is prepared in a state with a closed-channel trimer at vanishing inter-channel coupling, which is then switched on to a finite value; (ii) the system is prepared in the zero-range (open-channel) three-body bound state, and the coupling is then reduced to a finite one, i.e., the effective range is switched on.

\section{Problem formulation}
The model considered is a system of $d$-dimensional three-component fermions of equal masses $m$ immersed in a large volume $L^d$ with periodic boundary conditions. The dimension $d$ is treated as a continuous parameter entering the momentum integrals (a similar approach to three-component fermions with three-body forces in arbitrary spatial dimensions was used in Ref.~\cite{Czejdo_20}). It is assumed that the two-body interactions between particles are switched to resonance magnitudes, provided that only the three-body effects \cite{Valiente_19} are taken into account. A contact ($\delta$-like) interaction is known to be renormalizable only in the one-dimensional case. At the same time, in higher dimensions $d>1$, already in the four-body sector of identical bosons, an additional length scale and coupling should be introduced \cite{Hryhorchak_22} to make the Hamiltonian self-adjoint. In the case of equal-mass fermions with the three-body interaction, where the Efimov effect does not occur \cite{Polkanov_24}, the situation is more affirmative. However, to study the finite-range effects on the formation of closed-channel trimers, let us consider a local model of the narrow Feshbach resonance in the three-body sector
\begin{eqnarray}\label{H}
H=\sum_{\sigma}\sum_{\bf p}\varepsilon_{\bf p}f^{\dagger}_{\sigma,{\bf p}}f_{\sigma,{\bf p}}+\sum_{\bf p}\left[\frac{\varepsilon_{\bf p}}{3}+\delta\nu_{\Lambda}\right]c^{\dagger}_{\bf p} c_{\bf p}\nonumber\\
	+\frac{g}{L^d}\sum_{\{{\bf p}_{\sigma}\}}c^{\dagger}_{{\bf p}_{1}+{\bf p}_{2}+{\bf p}_{3}}f_{3,{\bf p}_{3}}f_{2,{\bf p}_{2}}f_{1,{\bf p}_{1}}+\textrm{h.c.},
\end{eqnarray}
where $\varepsilon_{\bf p}=\frac{{\bf p}^2}{2m}$ (Planck's constant $\hbar=1$), $\sigma=1,2,3$ denotes the `color' index, and all momentum sums $\sum_{\bf p}$ are taken with the ultraviolet (UV) cutoff $\Lambda$ settled. Constant $g=1/(mr^{2-d}_0)$ (with $r_0$ being the effective range of interaction) provides the inter-channel coupling, and $\delta\nu_{\Lambda}$ is the $\Lambda$-dependent detuning for the resonance position. The atomic and composite-particle creation and annihilation operators satisfy the anti-commuting relations $\{c_{\bf p}, c^{\dagger}_{{\bf p}'}\}=\delta_{{\bf p},{\bf p}'}$, $\{f_{\sigma,{\bf p}}, f^{\dagger}_{\sigma',{\bf p}'}\}=\delta_{\sigma,\sigma'}\delta_{{\bf p},{\bf p}'}$ (and zero for all other pairs). At zero inter-channel coupling, the number of fermions $\sum_{\bf p}f^{\dagger}_{\sigma,{\bf p}}f_{\sigma,{\bf p}}$ of each `color' and the number of closed-channel trimers $\sum_{\bf p}c^{\dagger}_{\bf p} c_{\bf p}$ are separately conserved. Any nonzero $g$s reduce the number of integrals of motion to three
\begin{eqnarray}\label{N_f}
N_{\sigma}=\sum_{\bf p}f^{\dagger}_{\sigma\bf p}f_{\sigma \bf p}+\sum_{\bf p}c^{\dagger}_{\bf p}c_{\bf p},
\end{eqnarray}
which, when combined, guarantee conservation of the total number of fermions $N=\sum_{\sigma}N_{\sigma}$. Therefore an arbitrary three-body state $|\Psi_{\bf p}(t)\rangle$ for fermions of different `colors' and total momentum ${\bf p}$ should be written as follows:
\begin{align}\label{Psi}
&|\Psi_{\bf p}(t)\rangle=\psi_{\bf p}(t)c^{\dagger}_{\bf p}|0\rangle\nonumber\\
&+\frac{1}{L^d}\sum_{\{{\bf p}_{\sigma}\}}^{\bf p}\psi_{{\bf p}_{1},{\bf p}_{2},{\bf p}_{3}}(t)f^{\dagger}_{1,{\bf p}_1}f^{\dagger}_{2,{\bf p}_2}f^{\dagger}_{3,{\bf p}_{3}}|0\rangle,
\end{align}
where $|0\rangle$ is the normalized vacuum state, and $\sum_{\{{\bf p}_{\sigma}\}}^{\bf p}=\sum_{{\bf p}_{1},{\bf p}_{2},{\bf p}_{3}}\delta_{\sum_{\sigma}{\bf p}_\sigma,{\bf p}}$ is used for brevity of the notations. Normalization of (\ref{Psi}) implies at any time moment $|\psi_{\bf p}(t)|^2+\frac{1}{L^{2d}}\sum_{\{{\bf p}_{\sigma}\}}^{\bf p}|\psi_{{\bf p}_{1},{\bf p}_{2},{\bf p}_{3}}(t)|^2=1$. The Schr\"odinger equation with Hamiltonian (\ref{H}) fixes the amplitudes $\psi_{\bf p}(t)$ and $\psi_{{\bf p}_{1},{\bf p}_{2},{\bf p}_{3}}(t)$
\begin{align}\label{psi_Eqs_1}
i\partial_t\psi_{\bf p}(t)=\left[\frac{\varepsilon_{\bf p}}{3}+\delta\nu_{\Lambda}\right]\psi_{\bf p}(t)+\frac{g}{L^d}\sum^{{\bf p}}_{\{{\bf p}_{\sigma}\}}\psi_{{\bf p}_{1},{\bf p}_{2},{\bf p}_{3}}(t),
\end{align}
\begin{eqnarray}\label{psi_Eqs_2}
i\partial_t\psi_{{\bf p}_{1},{\bf p}_{2},{\bf p}_{3}}(t)=\sum_{\sigma}\varepsilon_{{\bf p}_{\sigma}}\psi_{{\bf p}_{1},{\bf p}_{2},{\bf p}_{3}}(t)+g\psi_{\bf p}(t).  
\end{eqnarray}
Let us first construct the zero total-momentum (${\bf p}= 0$) stationary solution $\psi_{\bf 0}(t)=e^{-it\epsilon_{g}}\psi_{\bf 0}$, $\psi_{{\bf p}_{1},{\bf p}_{2},{\bf p}_{3}}(t)=e^{-it\epsilon_{g}}\psi_{{\bf p}_{1},{\bf p}_{2},{\bf p}_{3}}$ corresponding to the three-body bound state with energy $\epsilon_{g}$. Any solution with finite trimer momentum can be easily designed by the Galilean invariance $\epsilon_{g}\to \epsilon_{g}+\varepsilon_{\bf p}/3$. From the second equation (\ref{psi_Eqs_2}) of the system, one readily obtains
\begin{eqnarray}\label{psi_123}
\psi_{{\bf p}_{1},{\bf p}_{2},{\bf p}_{3}}=-\frac{g\psi_{\bf 0}}{\sum_{\sigma}\varepsilon_{{\bf p}_{\sigma}}-\epsilon_g}.
\end{eqnarray}
Note that the denominator is never zero because $\epsilon_{g}<0$. After substituting into the first equation, we can uncover the condition for the existence of a non-trivial solution ($\psi_{\bf 0}\neq 0$)
\begin{align}
\epsilon_g=\delta\nu_{\Lambda}-g^2\Pi(\epsilon_g),
\end{align}
where the divergent in the limit $\Lambda \to \infty$ three-particle scattering bubble \cite{Drut_18,Hryhorchak_22} at zero momentum reads: $\Pi(\epsilon_g)=\frac{1}{L^{2d}}\sum^{{\bf 0}}_{\{{\bf p}_{\sigma}\}}\frac{1}{\sum_{\sigma}\varepsilon_{{\bf p}_{\sigma}}-\epsilon_g}$. The latter sums can be transformed into UV-divergent integrals by subsequently taking the limit $L^d\to \infty$. The $\Lambda$-dependence of the detuning parameter $\delta\nu_{\Lambda}$ should be chosen to compensate for these divergences. At this point, it is instructive to consider the zero-range ($r_0\to 0$ and consequently $g\to \infty$) broad-resonance limit. Keeping the trimer binding energy $\epsilon_{\infty}=\epsilon_{g\to \infty}$ fixed, one can write down the detuning as follows: $\delta\nu_{\Lambda}=g^2\Pi(\epsilon_{\infty})$. On the other hand, in this limit, our model (\ref{H}) is identical to $SU(3)$ fermions mutually interacting through a contact three-body potential
\begin{eqnarray}\label{Phi_3}
\frac{g_{3,\Lambda}}{L^{2d}}\sum_{\{{\bf p}_{\sigma}\}}\sum^{\{{\bf p}_{\sigma}\}}_{\{{\bf p}'_{\sigma}\}}f^{\dagger}_{1,{\bf p}_{1}}f^{\dagger}_{2,{\bf p}_{2}}f^{\dagger}_{3,{\bf p}_{3}}f_{3,{\bf p}'_{3}}f_{2,{\bf p}'_{2}}f_{1,{\bf p}'_{1}},
\end{eqnarray}
with bare cutoff-dependent coupling $g_{3,\Lambda}$. It is straightforward to show that the three-body bound state with zero center-of-mass momentum for this model is given by the second term in (\ref{Psi}), i.e. $|\Psi^{\infty}_{\bf 0}(t)\rangle=\frac{1}{L^{d}}\sum^{{\bf 0}}_{\{{\bf p}_{\sigma}\}}\psi^{\infty}_{{\bf p}_{1},{\bf p}_{2},{\bf p}_{3}}(t)f^{\dagger}_{1,{\bf p}_1}f^{\dagger}_{2,{\bf p}_2}f^{\dagger}_{3,{\bf p}_{3}}|0\rangle$, with the normalized amplitude $\psi_{{\bf p}_{1},{\bf p}_{2},{\bf p}_{3}}(t)$ being in Lorentzian form (\ref{psi_123})
\begin{eqnarray}\label{psi_0}
\psi^{\infty}_{{\bf p}_{1},{\bf p}_{2},{\bf p}_{3}}(t)=\frac{1}{\sqrt{\Pi'(\epsilon_{\infty})}}\frac{e^{-it\epsilon_{\infty}}}{\sum_{\sigma}\varepsilon_{{\bf p}_{\sigma}}-\epsilon_{\infty}},
\end{eqnarray}
(from now on, the prime near $\Pi(\epsilon_{\infty})$ denotes the derivative; note that $\Pi'(\epsilon_{\infty})$ is UV-finite). Wavefunction (\ref{psi_0}) describes the open-channel trimer. An eigenvalue $\epsilon_{\infty}$ of the Hamiltonian with interaction (\ref{Phi_3}) corresponding to the zero-range bound-state is related to the bare coupling via the equation $g^{-1}_{3,\Lambda}=-\Pi(\epsilon_{\infty})$. The latter condition connects the detuning parameter of model (\ref{H}) to the bare three-body coupling constant $\delta\nu_{\Lambda}=-g^2/g_{3,\Lambda}$. In such a way, all observables in the limit of broad resonance ($g\to \infty$) can be expressed by a single phenomenological parameter $\epsilon_{\infty}$, the three-body binding energy. At nonzero ranges of the interaction potential, when the theory is characterized by two length scales, except the binding energy $\epsilon_g$, one can, for instance, introduce a dimensionless parameter $\epsilon_g/\epsilon_{\infty}$ which measures the relative `distance' to the broad resonance. Below, we mainly focus on the infinite-volume limit. At large but finite $L^d$, however, the positive-energy states are also shifted by the three-body interaction.

The solution to the time-dependent Schr\"odinger equation [see Eqs.~(\ref{psi_Eqs_1}) and (\ref{psi_Eqs_2})] can be found by applying the Laplace transform of the appropriate amplitudes $\psi_{\bf 0}(t)$ and $\psi_{{\bf p}_{1},{\bf p}_{2},{\bf p}_{3}}(t)$. Making use of notations $\bar{\psi}_{\bf 0}(\nu)=\int^{\infty}_0dt\,e^{-\nu t}\psi_{\bf 0}(t)$ and $\bar{\psi}_{{\bf p}_{1},{\bf p}_{2},{\bf p}_{3}}(\nu)=\int^{\infty}_0dt\,e^{-\nu t}\psi_{{\bf p}_{1},{\bf p}_{2},{\bf p}_{3}}(t)$, and after some algebraic manipulations, one can find explicit expressions for the Laplace-transformed amplitudes
\begin{eqnarray}\label{bar_psi_3}
\bar{\psi}_{{\bf p}_{1},{\bf p}_{2},{\bf p}_{3}}(\nu)=-\frac{g\bar{\psi}_{\bf 0}(\nu)+i\psi_{{\bf p}_{1},{\bf p}_{2},{\bf p}_{3}}(0)}{\sum_{\sigma}\varepsilon_{{\bf p}_{\sigma}}-i\nu},
\end{eqnarray}
\begin{eqnarray}\label{bar_psi}
\left\{i\nu-g^2[\Pi(\epsilon_{\infty})-\Pi(i\nu)]\right\}\bar{\psi}_{\bf 0}(\nu)=\nonumber\\i\psi_{\bf 0}(0)-ig\int^{{\bf 0}}_{\{{\bf p}_{\sigma}\}}\frac{\psi_{{\bf p}_{1},{\bf p}_{2},{\bf p}_{3}}(0)}{\sum_{\sigma}\varepsilon_{{\bf p}_{\sigma}}-i\nu},
\end{eqnarray}
(here we made a replacement $\frac{1}{L^{2d}}\sum^{{\bf 0}}_{\{{\bf p}_{\sigma}\}}\to\int^{{\bf 0}}_{\{{\bf p}_{\sigma}\}}$ valid for large volumes $L^d$). The obtained formulas are the most general solutions, describing any quench protocol for arbitrary initial three-body states. The only information about different wavefunctions at time $t=0$ is contained in the initial conditions $\psi_{\bf 0}(0)$ and $\psi_{{\bf p}_{1},{\bf p}_{2},{\bf p}_{3}}(0)$. By applying the Mellin transform to the two equations above, one identifies the three-body wavefunction (\ref{Psi}) at any time moment. This allows for the calculation of the time dependence of all the observables.

\section{Quench dynamics}
\begin{figure}[h!]
	\centerline{\includegraphics
		[width=0.245
		\textwidth,clip,angle=-0]{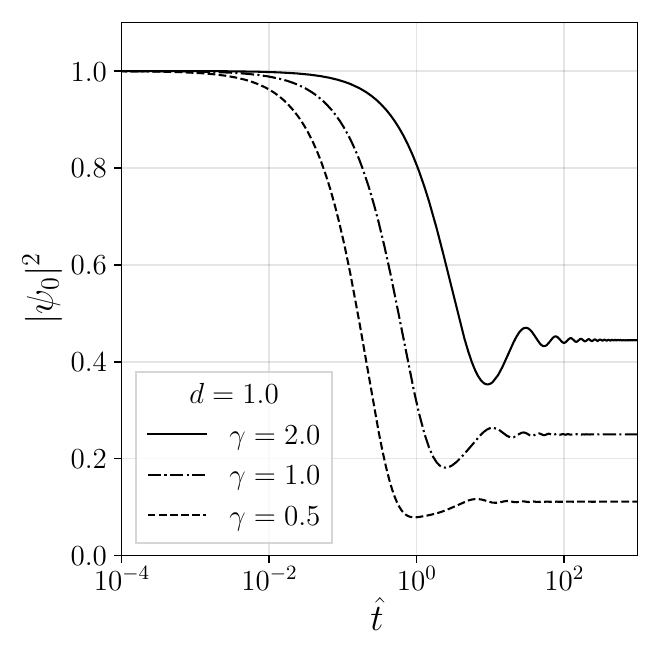}
        \includegraphics
		[width=0.245
		\textwidth,clip,angle=-0]{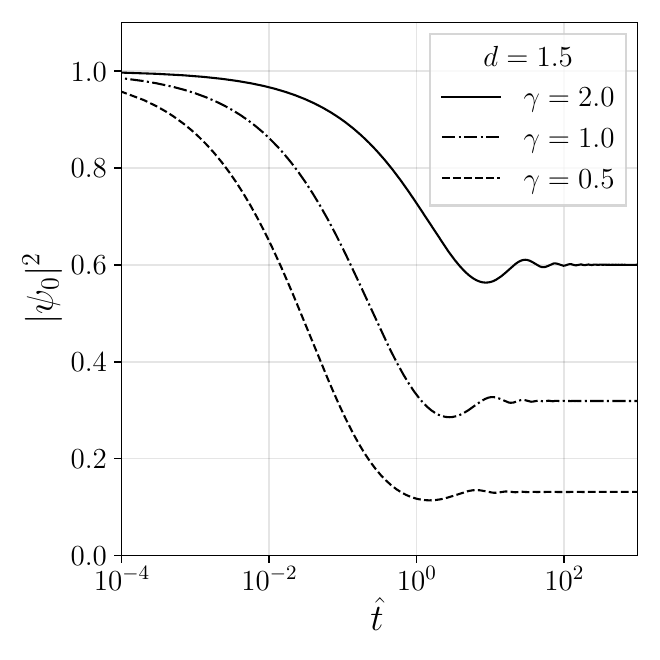}}
\caption{Probability of the closed-channel trimer observation, after interaction quench from $g=0$ to finite effective range, as a function of time ($\hat{t}=t|\epsilon_{\infty}|$) in different dimensions $d=1.0$ (left panel) and $d=1.5$ (right panel). Parameter $\gamma=\ln \frac{\epsilon_{\infty}}{\epsilon_g}$ measures `distance' to broad resonance ($\gamma=0$).}\label{3bi-fermi-dynamics-psi0_fig}
\end{figure}

\begin{figure}[h!]
	\centerline{\includegraphics
		[width=0.245
		\textwidth,clip,angle=-0]{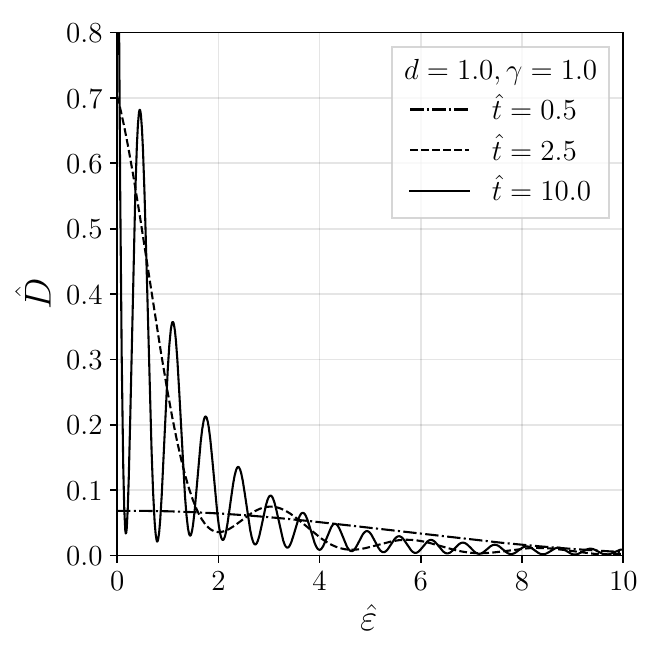}
        \includegraphics
		[width=0.245
		\textwidth,clip,angle=-0]{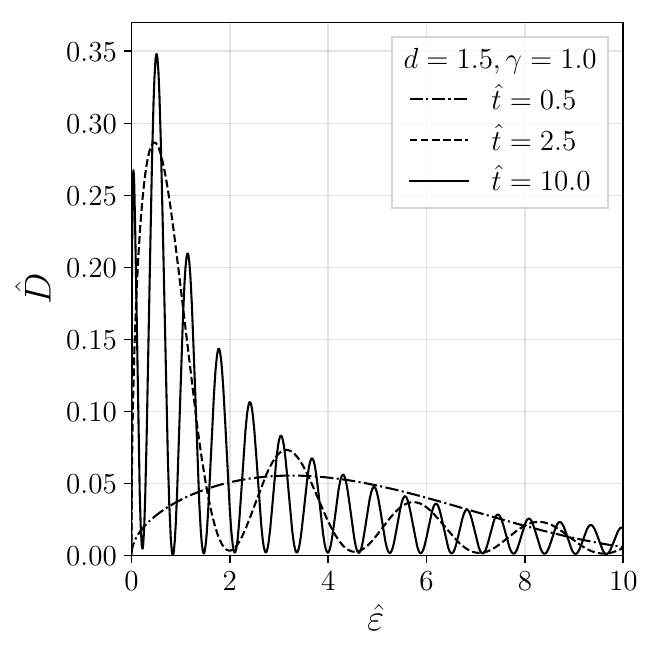}}
\caption{Probability density [in dimensionless units $\hat{D}(\hat{\mathcal{E}})=|\epsilon_{\infty}|D(\mathcal{E}/|\epsilon_{\infty}|)$] for three fermions to have kinetic energy $\mathcal{E}$ at different time moments and two spatial dimensions $d=1.0$ (left panel) and $d=1.5$ (right panel).}\label{3bi-fermi-dynamics-dens_fig}
\end{figure}

The first quench protocol suggests that initially the inter-channel coupling is almost turned off ($g\to 0$), and the system is prepared in the state with a single motionless closed-channel trimer, i.e., $|\Psi_{\bf 0}(0)\rangle\to c^{\dagger}_{\bf 0}|0\rangle$. Then, at the moment $t=0$, the interaction is switched on to some finite $g$s. The initial conditions for this quench protocol in our equations (\ref{bar_psi_3}) and (\ref{bar_psi}) materialize as follows: $\psi_{{\bf p}_{1},{\bf p}_{2},{\bf p}_{3}}(0)=0$ and $\psi_{{\bf 0}}(0)=1$. Within these initial values, the amplitudes are easily obtained. From a physical point of view, nonzero $g$s lead to a nonzero trimer binding energy, while the total energy is conserved after the quench energy pump. Therefore, the system cannot remain solely in the closed-channel molecule state. Instead, we should observe a partial exhaustion of the closed-channel trimer amplitude and an instantaneous increase in the three-fermionic amplitude $\psi_{{\bf p}_{1},{\bf p}_{2},{\bf p}_{3}}(t)$. The simplicity of these initial conditions allows for an analytic estimation of the late-time amplitude
\begin{align}\label{psi_0_infty}
\psi_{\bf 0}(t\to \infty)=\frac{e^{-it\epsilon_{g}}}{1+g^2\Pi'(\epsilon_{g})},
\end{align}
where the factor near the oscillating exponential function is just the residue of the trimer propagator at nonzero $g$. Consequently, the closed-channel trimer probability saturates at $|\psi_{\bf 0}(t\to\infty)|^2=[1+g^2\Pi'(\epsilon_g)]^{-2}$: at late times only the projection onto the bound state survives, while the contribution of the scattering states dephases. The above equation immediately fixes the behavior of $\int^{{\bf 0}}_{\{{\bf p}_{\sigma}\}}|\psi_{{\bf p}_{1},{\bf p}_{2},{\bf p}_{3}}(t)|^2$ at $t \to \infty$. Thanks to the simplicity of initial conditions, the amplitude $\psi_{{\bf p}_{1},{\bf p}_{2},{\bf p}_{3}}(t)$ depends only on the total kinetic energy $\mathcal{E}=\sum_{\sigma}\varepsilon_{{\bf p}_{\sigma}}$ of three atoms. Therefore, more information about the emergence of three-fermion states at positive energies $\mathcal{E}$ can be obtained by rewriting the integral as follows:
\begin{align}\label{}
\int^{{\bf 0}}_{\{{\bf p}_{\sigma}\}}|\psi_{{\bf p}_{1},{\bf p}_{2},{\bf p}_{3}}(t)|^2=\int^{\infty}_0d\mathcal{E}D(\mathcal{E},t),
\end{align}
where $D(\mathcal{E},t)$ is the probability density for three fermions of different `colors' to have total kinetic energy $\mathcal{E}$ at time moment $t$. In Fig.~\ref{3bi-fermi-dynamics-psi0_fig},
we present the results of numerical calculations of the function $|\psi_{\bf 0}(t)|^2$ time-dependence for two spatial dimensions $d=1.0$ (left panel) and $d=1.5$ (right panel), and three effective ranges $\epsilon_g/\epsilon_{\infty}=e^{-\gamma}$ Here $\gamma=0$ corresponds to zero-range ($g=\infty$) case. Independent of $d$, the probability of the closed-channel trimer realization initially decreases and then oscillates, while approaching limiting behavior (\ref{psi_0_infty}) at late times. The open-channel trimer, instead, becomes more visible over time. The three-fermion kinetic energy distribution $D(\mathcal{E},t)$ at several time moments is presented in Fig.~(\ref{3bi-fermi-dynamics-dens_fig}).
In general, the function $D(\mathcal{E},t)$ demonstrates oscillatory behavior on $\mathcal{E}$, with the period decreasing over time.

\begin{figure}[h!]
	\centerline{\includegraphics
		[width=0.245
		\textwidth,clip,angle=-0]{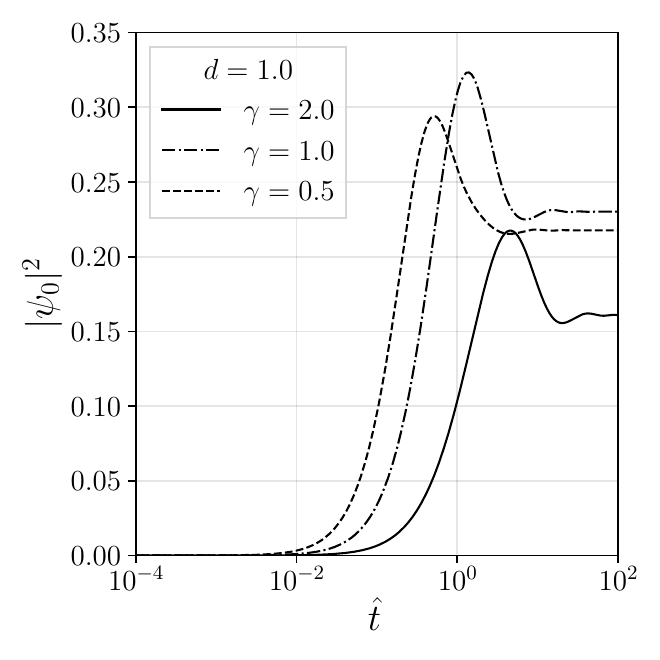}
        \includegraphics
		[width=0.245
		\textwidth,clip,angle=-0]{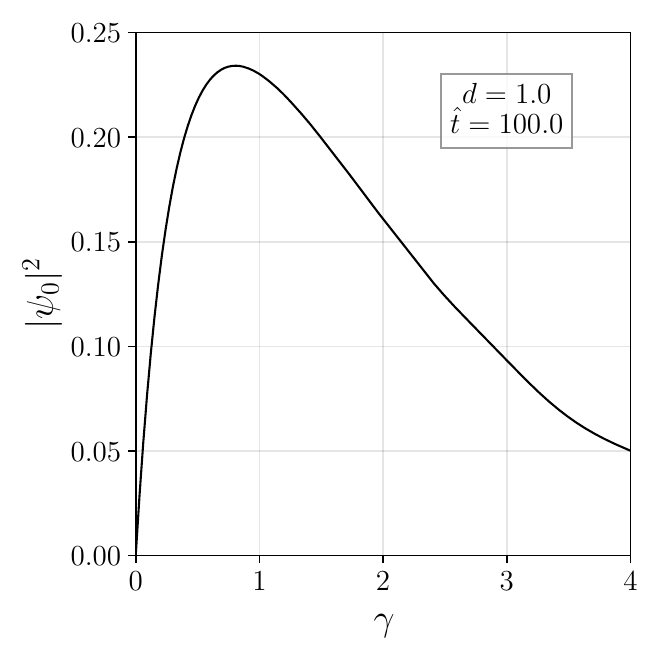}}
       \centerline{\includegraphics
		[width=0.245
		\textwidth,clip,angle=-0]{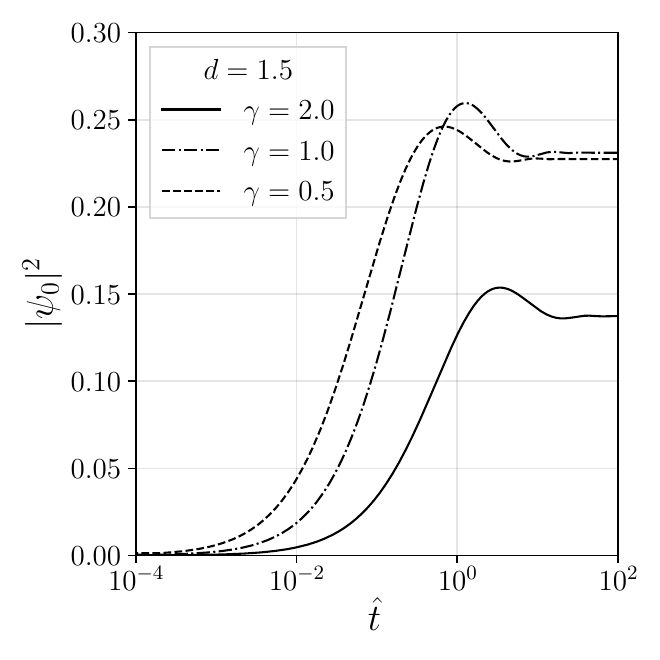}
        \includegraphics
		[width=0.245
		\textwidth,clip,angle=-0]{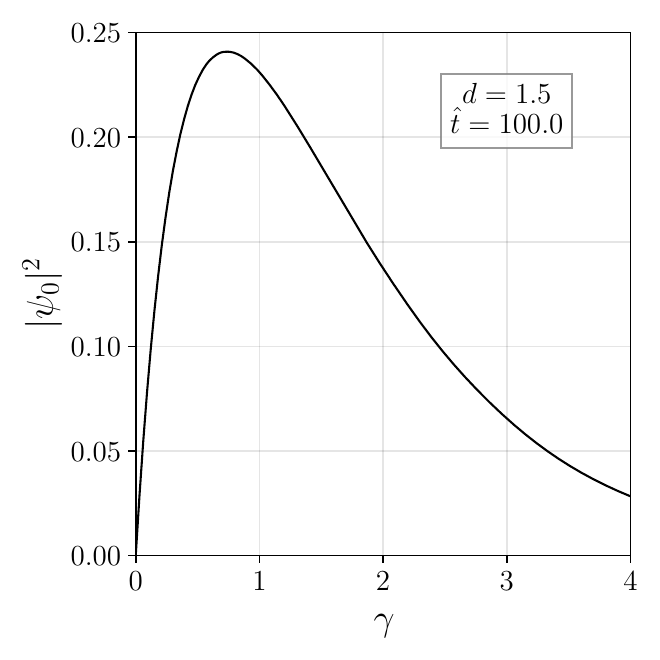}}
\caption{The time evolution (left panels) of the closed-channel trimer portion in the second scenario. Right panels show the non-monotonic dependence of the late-time magnitude of $|\psi_{\bf 0}(t)|^2$ on the effective range.}\label{3bi-fermi-dynamics-psi02_fig}
\end{figure}

\begin{figure}[h!]
	\centerline{\includegraphics
		[width=0.245
		\textwidth,clip,angle=-0]{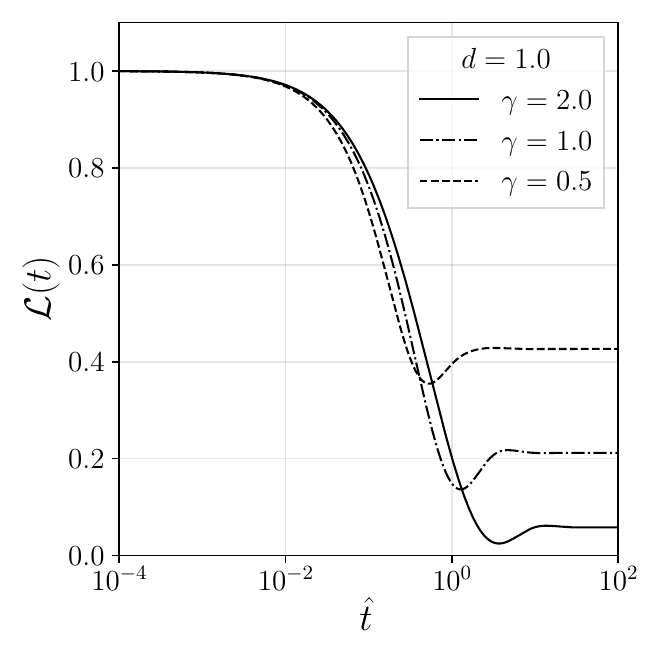}
        \includegraphics
		[width=0.245
		\textwidth,clip,angle=-0]{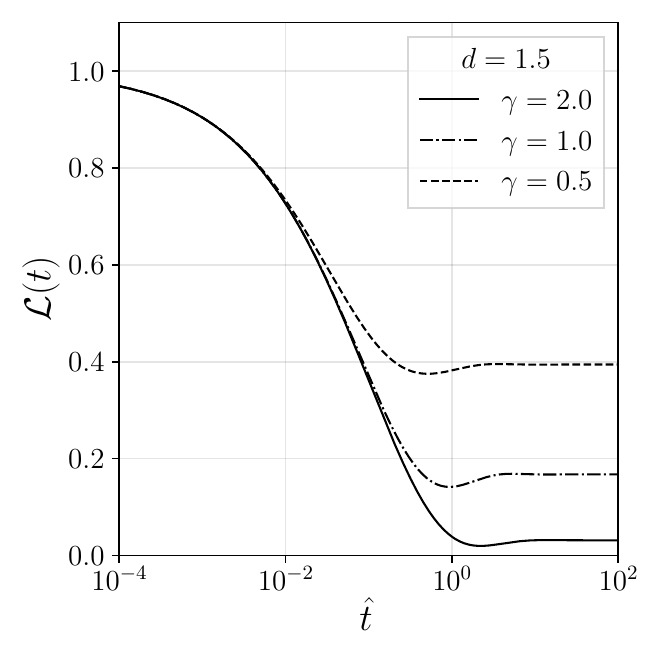}}
\caption{The modulus-squared overlap (\ref{overlap}) between the initial state and the wave function at an arbitrary time moment in the second scenario.}\label{3bi-fermi-dynamics-psi0-ginf-overlap_fig}
\end{figure}

In the second quench scenario, we assume that the system initially (at $t=0$) is prepared in the open-channel trimer state ($g\to \infty$) described by the wavefunction (\ref{psi_0}), and then the range of the interaction potential is suddenly switched on to a nonzero magnitude (to finite $g$). In the picture described, the closed-channel amplitude $\psi_{\bf 0}(t)$ is zero at the initial time, and its modulus increases after the interaction quench. The appropriate Laplace transform can be found in closed form
\begin{eqnarray}\label{psi_0_2nd}
\bar{\psi}_{\bf 0}(\nu)=\frac{ig}{\sqrt{\Pi'(\epsilon_{\infty})}}\frac{\Pi(\epsilon_{\infty})-\Pi(i\nu)}{\epsilon_{\infty}-i\nu}\nonumber\\
\times \frac{1}{g^2[\Pi(\epsilon_{\infty})-\Pi(i\nu)]-i\nu},
\end{eqnarray}
for the initial condition $\psi_{{\bf p}_{1},{\bf p}_{2},{\bf p}_{3}}(0)=\psi^{\infty}_{{\bf p}_{1},{\bf p}_{2},{\bf p}_{3}}(0)$. The probability of the closed-channel trimer emergence is computed as an average population of $c$-fermions
\begin{align}\label{}
\langle \Psi_{\bf 0}(t)|c^{\dagger}_{\bf 0}c_{\bf 0}|\Psi_{\bf 0}(t)\rangle=|\psi_{\bf 0}(t)|^2.
\end{align}
By applying the Mellin transform to Eq.~(\ref{psi_0_2nd}), rotating the integration contour in the complex plane, and calculating the resulting integral numerically, we plotted in Fig.~\ref{3bi-fermi-dynamics-psi02_fig}, the $|\psi_{\bf 0}(t)|^2$-behavior in the second scenario.
The obtained picture (left panels) is somewhat inverted from that in Fig.~\ref{3bi-fermi-dynamics-psi0_fig}. However, there is an important difference: the late-time (steady-state) magnitude of $|\psi_{\bf 0}(t)|^2$ reveals the non-monotonic dependence on the effective range of the interaction potential. As seen from the right panels in Fig.~\ref{3bi-fermi-dynamics-psi02_fig}, there is an optimal magnitude of $\gamma$ that maximizes the closed-channel trimer emergence. This is a somewhat paradoxical situation because the initial wavefunction is an eigenstate of the Hamiltonian in the broad resonance ($\gamma=0$) limit, and large $\gamma$ (small $g$) should be more preferable for the $c$-particle survival. On the other hand, an increase in the effective range distances the initial wave function from the Hamiltonian eigenstate in Hilbert space. In order to reveal the wavefunction overlap at the initial moment and at an arbitrary nonzero time, we computed another quantity of interest that characterizes the system's evolution
\begin{align}\label{overlap}
\langle \Psi_{\bf 0}(0)|\Psi_{\bf 0}(t)\rangle=\int^{{\bf 0}}_{\{{\bf p}_{\sigma}\}}\psi^{\infty}_{{\bf p}_{1},{\bf p}_{2},{\bf p}_{3}}(0)\psi_{{\bf p}_{1},{\bf p}_{2},{\bf p}_{3}}(t),
\end{align}
which, after being modulus squared, is often referred to as the Loschmidt echo \cite{Peres_84,Jalabert_01,Gorin_06,Goussev_12} [denoted below as $\mathcal{L}(t)$]. In the present two-channel setting, $\mathcal{L}(t)$ is the probability to find the system in the initial open-channel trimer state (the return probability); a related quantity, the Loschmidt amplitude, is the characteristic function of the work distribution after a quench \cite{Silva_08} and is used to detect non-analytic behavior of the post-quench dynamics \cite{Heyl_13}. This overlap, which can be represented in terms of a single integral, also indicates the depletion of the open-channel three-fermion bound state. We have studied the impact of finite ranges on the temporal behavior of $\mathcal{L}(t)$ in Fig.~\ref{3bi-fermi-dynamics-psi0-ginf-overlap_fig}.
The steady-state magnitude of the Loschmidt echo $\mathcal{L}(\infty)$ brings no surprises: for larger $\gamma$ (i.e., larger effective ranges), the Hamiltonian eigenstates are farther from the initial wave function corresponding to the three-body broad-resonance bound state.

\section{Summary}
In conclusion, we have studied the quench dynamics of the low-dimensional $SU(3)$ fermions with the three-body interaction. In particular, adopting a model similar to that describing the two-body narrow Feshbach resonance, we considered two quench protocols for a minimal non-trivial composition of the system. The first one assumes an initial state with the closed-channel trimer prepared at zero inter-channel coupling. Then this coupling is suddenly switched on to a nonzero value, triggering non-trivial dynamics in the system. The second scenario proceeds as follows: the effective range is fine-tuned to zero, then increased to some nonzero value. The system initially is prepared in the open-channel three-fermion bound state. Our exact full-time solution of the Schr\"odinger equation revealed that, in both protocols, the system supports long-time steady-state behavior with the coexistence of the closed-channel trimer and the open-channel three-body bound state. Although the two quench protocols are, in some sense, inverse, the system's properties differ. Specifically, we have detected a non-monotonic dependence of the late-time closed-channel trimer emergence on the effective range parameter in the second interaction-quench scenario. The obtained results can be tested in cold-atom experiments with narrow resonances in which the three-body channel dominates. They provide a benchmark for the few-body part of the many-body quench dynamics in $SU(3)$ Fermi gases with three-body forces, where finite density and the quantum anomaly are expected to play important roles. Therefore, a natural extension of this work is to consider quench protocols in the finite-density system, with a time-dependent coupling $g(t)$. It would also be interesting to study the evolution of bosonic systems with three-body interaction, where the few-body physics \cite{Nishida_17,Guijarro_et_al,Nishida_18,Sekino_Nishida_18,Hryhorchak_22,Polkanov_26a} is far richer.

\begin{center}
	{\bf Acknowledgments}
\end{center}
Discussions with O.~Hryhorchak are gratefully acknowledged. 
V. Polkanov was partly supported by Project FF-29Nf (No.~0126U001581) from the Ministry of Education and Science of Ukraine.

%\section{Appendix}

\end{document}